\documentclass[fleqn,usenatbib]{mnras}
\usepackage{newtxtext,newtxmath}
\usepackage[T1]{fontenc}
\usepackage{comment}
\DeclareRobustCommand{\VAN}[3]{#2}
\let\VANthebibliography\thebibliography
\def\thebibliography{\DeclareRobustCommand{\VAN}[3]{##3}\VANthebibliography}
\definecolor{blazeorange}{rgb}{1.0, 0.6, 0.2}
\definecolor{seagreen}{rgb}{0.18, 0.55, 0.34}
\definecolor{rufous}{rgb}{0.66, 0.11, 0.03}
\definecolor{royalfuchsia}{rgb}{0.79, 0.17, 0.57}
\definecolor{scarlet}{rgb}{1.0, 0.13, 0.0}
\definecolor{royalpurple}{rgb}{0.47, 0.32, 0.66}
\definecolor{darkblue}{rgb}{0, 0, 0.66}
\definecolor{violet}{rgb}{0.5,0.,0.5}

\usepackage{ulem}
\usepackage{graphicx}	
\usepackage{amsmath}	
\usepackage{subcaption}
\title[Are lGRB Jets Launched by MADs?]{Are Long Gamma-Ray Burst Jets Launched by MADs?}
\author[Garc\'ia-Garc\'ia et al.]{
Leonardo~García-García,$^{1}$\thanks{E-mail: lgarcia@astro.unam.mx}
Gibran Morales-Rivera,$^{1}$\thanks{E-mail: gibranmr@gmail.com}
Ramandeep Gill,$^{2,3}$
Diego~L\'opez-C\'amara,$^{4}$
\newauthor Enrique~Moreno~M\'endez$^{5}$ \\
$^{1}$ Instituto de Astronom{\'\i}a, Universidad Nacional Aut\'onoma de M\'exico, Apartado Postal 70-264, 04510 M\'exico, CDMX, Mexico\\
$^{2}$ Instituto de Radioastronomía y Astrof\'isica, Universidad Nacional Aut\'onoma de M\'exico, Antigua Carretera a P\'atzcuaro \# 8701,\\ Ex-Hda. San Jos\'e de la Huerta, Morelia, Michoac\'an, M\'exico C.P. 58089, M\'exico\\
$^{3}$ Astrophysics Research Center of the Open university (ARCO), The Open University of Israel, P.O Box 808, Ra'anana 43537, Israel\\
$^{4}$ Instituto de Ciencias Nucleares, Universidad Nacional Aut\'onoma de M\'exico, Apartado Postal 70-264, 04510 M\'exico, CDMX, Mexico\\
$^{5}$ Facultad de Ciencias, Universidad Nacional Aut\'onoma de M\'exico, Apartado Postal 70-542, 04510 M\'exico, CDMX, M\'exico\\
}

\date{Accepted XXX. Received YYY; in original form ZZZ}
\pubyear{\the\year{}}

\begin{document}
\setlength{\tabcolsep}{3pt}
\label{firstpage}
\pagerange{\pageref{firstpage}--\pageref{lastpage}}
\maketitle
\begin{abstract}
The exact launching mechanism of ultra-relativistic jets in gamma-ray bursts (GRBs) remains unclear. In the collapsar scenario, recent numerical simulations favour the Blandford--Znajek mechanism operating in magnetically arrested discs (MADs). Using time-dependent accretion histories derived from \textsc{MESA} progenitors, the coupled evolution of the accretion disc, black hole (BH) mass and spin, and magnetic flux at the event horizon is followed within a semi-analytical framework. It is shown that MAD-driven jets can reproduce the observed distribution of long GRBs over a wide range of durations ($0.2\,{\rm s}\lesssim T_{90,z}\lesssim250\,{\rm s}$) and energetics ($10^{50}\lesssim E_{\gamma,\rm iso}({\rm erg})\lesssim10^{53}$). At disc formation, BH masses of $6.93\lesssim M_{\rm BH,0}/M_\odot\lesssim23.22$ and dimensionless spins of $0.62\lesssim a_{*,0}\lesssim0.84$ are obtained. The MAD state is reached after several minutes, with its onset governed by the initial magnetic flux and the outflow-regulated accretion rate. Magnetic fields of a few $\times10^{13}\,{\rm G}$ and high BH spins ($0.7\lesssim a_*\lesssim1$) at MAD onset are favoured by the observations. The declining accretion rate prevents the BHs from reaching low torque-equilibrium spins predicted for sustained MADs. Modest disc outflows ($\dot M\propto r^{0.36}$) are favoured, in agreement with radiatively inefficient accretion flow models. Energy extracted during the pre-MAD phase may power GRB-associated broad-lined Type Ic supernovae.
\end{abstract}


\section{Introduction}
Gamma-ray bursts (GRBs) are among the most luminous transient events in the Universe \citep[see, e.g.,][for reviews]{Piran2004,Kumar2015}. Long GRBs (lGRBs), conventionally characterised by prompt-emission durations of $T_{90}\gtrsim2\,{\rm s}$ \citep{Kouveliotou1993}, are widely interpreted within the \textit{collapsar} scenario \citep{Woosley1993,MacFadyen1999}, in which the core collapse of a rapidly rotating and massive star ($M_{\rm ZAMS}\gtrsim20$--$30\,M_\odot$) may lead to the formation of a rapidly spinning black hole (BH) surrounded by a hyper-accreting disc. Accretion and magnetic processes near the BH can then power bipolar, ultra-relativistic jets that propagate through the stellar envelope and, after breaking out, produce the observed $\gamma$-ray emission \citep{Lazzati2012,Mizuta2013,Gottlieb2022ApJ}. Rapidly rotating pre-collapse stars can be obtained through rotationally induced, chemically homogeneous mixing \citep{Woosley2006,2007vdHeuvelYoon}, or through post-common-envelope, tidally synchronised stars \citep{2007Brown,2014EMM}. This framework naturally accounts for the observed association between lGRBs and broad-lined Type Ic supernovae \citep{Hjorth2003,Woosley2006ARA&A}. 

A leading mechanism for powering the relativistic jets in lGRBs is the Blandford--Znajek (BZ) mechanism \citep{Blandford1977}, as supported by both theoretical studies \citep{Lee2000,McKinney2005,EMM2011,Lloyd-Ronning2019} and numerical simulations \citep{Barkov2008,Komissarov2009,Gottlieb2022MNRAS}. In this mechanism, large-scale poloidal magnetic fields threading the horizon of a rapidly spinning BH extract its rotational energy, generating a powerful Poynting-flux-dominated outflow. The resulting jet power scales approximately as $L_j\propto \Phi_{\rm BH}^{2} \ a_{*}^{2}$, where $\Phi_{\rm BH}$ is the magnetic flux accumulated on the BH horizon and $a_{*}$ is the dimensionless BH spin parameter \citep{Tchekhovskoy2010,Tchekhovskoy2011,Lowell2024}. Magnetic fields of the order of $10^{14}$--$10^{15}$~G near the horizon have been estimated to account for the observed lGRB luminosities \citep{Lee2000,Tchekhovskoy2015}.

When $\Phi_{\rm BH}$ becomes dynamically important, the accretion flow can transition into a magnetically arrested disc \citep[MAD;][]{Narayan2003}. In this regime, the large magnetic flux threading the horizon enables the BZ mechanism to operate at high efficiency and power strong Poynting-flux-dominated jets \citep{Tchekhovskoy2011,Lowell2024,Wu2025,Jacquemin2025}. The MAD state therefore represents a critical stage in jet launching and evolution, in which the interplay between magnetic-flux accumulation and accretion regulates the jet power \citep{Gottlieb2023ApJ958L,Shibata2024,Urrutia2025}. Recent GRMHD simulations suggest that dynamo processes can generate or amplify large-scale poloidal magnetic fields, potentially facilitating their transport towards the BH and the transition to the MAD state \citep{JacqueminIde2024, Shibata2025, Chan2026, Gottlieb2026}.

Although the MAD state provides favourable conditions for efficient BZ-powered jet production, its formation during the collapsar phase is not guaranteed. The formation and evolution of MADs in collapsars depend sensitively on the magnetic flux supplied by the progenitor, the time-dependent accretion rate, and the efficiency with which magnetic fields are advected towards the BH \citep{Xie2019,Begelman2022,Jacquemin-Ide2024}.

Previous studies of lGRB central engines have often adopted simplified prescriptions for the mass accretion rate and magnetic flux \citep[e.g.][]{Gottlieb2024,Jacquemin-Ide2024,Wu2025}. However, calculations using stellar-evolution codes such as \textsc{MESA} reveal complex pre-collapse density and angular-momentum structures, which can give rise to strongly time-dependent accretion histories following core collapse \citep{Paxton2023}. The resulting evolution of the accretion rate and disc properties affects the mass and spin evolution of the BH and the accumulation of magnetic flux at its horizon. A self-consistent treatment of this coupled evolution is therefore essential to determine whether and when a collapsar reaches the MAD state, and whether the resulting BZ jet can reproduce the observed properties of lGRBs.

In this Letter, it is shown that BZ-powered jets within a self-consistent, time-dependent collapsar model can reproduce the broad distribution of observed lGRBs in the $E_{\gamma,\rm iso}$--$T_{90,z}$ plane. In Section~\ref{s:MESA}, post-collapse accretion histories are derived from \textsc{MESA} progenitors. In Section~\ref{s:BH_evo}, the coupled evolution of the BH and magnetic flux is followed to determine the BZ jet power. In Section~\ref{s:results}, the resulting jet properties are presented and compared with the observed lGRB population. Finally, in Sections~\ref{s:summary} and \ref{sec:conclusions}, the implications of the results are discussed and the conclusions are presented.

\section{Stellar Models at Core-Collapse}
\label{s:MESA}
In order to construct a time-dependent collapsar model, the structure of the stellar progenitors is determined at the onset of core collapse. A key requirement for disc formation around the nascent BH is that the progenitor retains sufficient angular momentum. Low metallicity favours angular-momentum retention by reducing mass loss through line-driven winds, consistent with the observed preference of lGRBs for metal-poor environments \citep{MacFadyen1999, Graham+13, Vergani+15, Kruhler+15}. A metallicity of $Z = 0.01Z_\odot$ (with $Z_\odot = 0.014$) is therefore adopted, within the range commonly considered for collapsar progenitors \citep{Woosley2006, Yoon+06, Aguilera-Dena+18, Renzo+26}, without exploring metallicity variations. Rapidly rotating progenitors are also assumed, as motivated by chemically homogeneous evolution \citep{Cantiello+07, Langer-12, Maeder-Meynet-20}, although binary interactions may provide alternative pathways to rapid rotation \citep{2008Brown,2014EMM,Chrimes2020}.

Following the stellar-evolution setup of \citet{Morales-Rivera+26}, models with $M_{\rm ZAMS} = 20, 25, 30, 35$ and $40\,M_\odot$ are evolved from the pre-ZAMS stage to the onset of core silicon exhaustion ($X_{\rm Si}\lesssim10^{-3}$), immediately preceding core collapse, using \textsc{MESA} version 22.05.1 \citep{Paxton+11,Paxton+13,Paxton+15,Paxton+18,Paxton+19}. The models are initialised at the pre-ZAMS stage with a normalised equatorial surface rotation $\hat\Omega_0\equiv\Omega_0/\Omega_{\rm crit}=0.8$ (where $\Omega_{\rm crit}$ is the critical angular velocity at the centrifugal break-up limit, accounting for radiation pressure via the Eddington factor) and the mass loss is described by the \textit{Dutch} wind scheme, $\dot{M}_{\rm wind}=\eta_{\rm wind}\dot{M}_{\rm Dutch}$ \citep{Glebbeek+09}, with $\eta_{\rm wind}=0.2$. This reduction allows the stellar cores to retain the specific angular momentum required for disc formation at collapse, and is comparable to the factors of 0.1--0.3 applied to stellar winds in earlier models of collapsar progenitors \citep{Woosley2006,Yoon+06}.

The formalism of \citet{Kumar+08} is used to map the pre-collapse density and angular-momentum profiles onto fallback rates of mass and specific angular momentum, which are subsequently used to evolve the disc mass and angular momentum from disc formation ($t=t_0$), when a BH of mass $M_{\rm BH,0}$ and spin $a_{*,0}$ has formed. Table~\ref{tab:model-grid} summarises the resulting models. The mass accretion flow can operate as a neutrino-dominated accretion flow (NDAF) \citep{Popham+99,Narayan+01}, an advection-dominated accretion flow (ADAF) \citep{Narayan-Yi-94}, or in a transitional state between the two. In the NDAF regime, efficient neutrino cooling allows most of the fallback material to accrete through the disc. In the ADAF regime, by contrast, inefficient cooling leads to a geometrically thick disc and substantial mass loss through outflows. The radial dependence of the local mass accretion rate is described as

\begin{equation}
\label{eq:xi}
\dot{M}(r,t) = \dot{M}_{\rm acc}(t)
\left(\frac{r}{r_{\rm d}(t)}\right)^\xi\ ,
\end{equation}
where $\dot{M}_{\rm acc}(t)=M_{\rm d}(t)/t_{\rm acc}$ is the mass accretion rate at the outer disc radius $r_{\rm d}(t)$, $M_{\rm d}$ is the disc mass, and $t_{\rm acc}$ is the viscous accretion time. The parameter $\xi$ controls the strength of the disc outflows. Motivated by \citet{McKinney+12,Yuan+12, Lalakos2025}, the range $0\leq\xi\leq1$ is considered, with $\xi=0$ corresponding to no mass loss and increasing $\xi$ to progressively stronger outflows.

\begin{table}
\centering
\renewcommand{\arraystretch}{1.2}
\begin{tabular}{ccccc}
\hline
$M_{\rm ZAMS}\ ^{\rm 1}$ &
$\hat{\Omega}_0\ ^{\rm 2}$ &
$M_{\rm pre\text{-}cc}\ ^{\rm 3}$ &
$M_{\rm BH,0}\ ^{\rm 4}$ &
$a_{*,0}\ ^{\rm 5}$ \\
$(M_\odot)$ & & $(M_\odot)$ & $(M_\odot)$ & \\
\hline
20 & 0.8 & 11.66 & 6.93  & 0.72 \\
25 & 0.8 & 16.76 & 9.01  & 0.69 \\
30 & 0.8 & 19.84 & 14.96 & 0.84 \\
35 & 0.8 & 22.42 & 20.29 & 0.67 \\
40 & 0.8 & 25.24 & 23.22 & 0.62 \\
\hline
\end{tabular}
\caption{Stellar and remnant properties of the models. $^{1}$ZAMS mass;
$^{2}$normalised surface rotation; $^{3}$progenitor mass at the onset
of core collapse; $^{4}$BH mass and $^{5}$BH dimensionless spin at the
onset of accretion-disc formation ($t_0$).}
\label{tab:model-grid}
\end{table}

\section{Black Hole Evolution \& Jet Power}
\label{s:BH_evo}
Using time-dependent accretion histories extracted from \textsc{MESA} progenitors, combined with the semi-analytical framework of \citet{Lowell2024} and \citet{Wu2025}, the coupled evolution of the accretion disc, BH mass and spin, and magnetic flux at the event horizon is followed during the collapsar phase.

The mass and spin of the BH evolve through the competing effects of accretion and electromagnetic energy extraction by the BZ mechanism \citep{Blandford1977}. Accretion increases the BH mass and can spin it up, whereas the BZ mechanism extracts rotational energy and angular momentum, acting to spin it down. Before the onset of the MAD state, the resulting jet power is given by
\begin{eqnarray}
\label{eq:L_BZ}
    L_{ \rm j, BZ}&=&
     \frac{\kappa\,f(a_*)}{4\pi c}\,\Phi_{\rm BH}^{2}\,\Omega_{\rm H}^{2}\, \quad\quad\\
    &\simeq& 2.3\times10^{50}\, \left(\frac{\Phi_{\rm BH}}{10^{28} \rm{\ G \ cm^2} }\right)^{2}\left(\frac{\omega_H}{0.41}\right)^2\left(\frac{M_{\rm BH}}{10\,M_\odot}\right)^{-2}
     \rm{erg \ s^{-1}}, \nonumber
\end{eqnarray}
where $\kappa$ is a dimensionless coefficient that depends on the magnetic-field geometry, $f(a_*)$ is a correction factor of order unity, and $\Omega_{\rm H}$ is the angular frequency of the BH horizon \citep[see][for further details]{Tchekhovskoy2010}. The corresponding dimensionless angular frequency is $\omega_{\rm H}\equiv2r_g\Omega_{\rm H}/c=a_{*}/(1+\sqrt{1-a_{*}^{2}})$ (with $r_g$ the gravitational radius of the BH). A value of $\kappa=0.05$ is adopted for a parabolic magnetic-field geometry and $f\simeq1$ is assumed in the normalised expression above. The value $\omega_{\rm H}\simeq0.41$ corresponds to $a_{*}=0.7$.

When the large-scale magnetic fields in the disc are weak and dynamically subdominant, the Novikov--Thorne \textit{thin}-disc model \citep[][hereafter NT]{Novikov1973} is adopted, with the BH mass and spin evolving according to \citet{Bardeen1972}. In the MAD regime, however, strong, large-scale magnetic fields modify the torque acting on the BH, and the NT description is no longer applicable. Since no self-consistent analytical model exists for BH evolution in the MAD regime, parametrised models calibrated against general-relativistic magnetohydrodynamic (GRMHD) simulations are commonly employed \citep[e.g.][]{Tchekhovskoy2011,Lowell2024}. Thus, a continuous transition between weakly and strongly magnetised accretion is adopted and the corresponding evolution of the BH mass and spin is followed \citep[for further details see][]{Wu2025}.

Following the treatment of \citet{Wu2025}, we characterise the transition between the NT and MAD regimes through the parameter $\Delta\equiv\Phi_{\rm BH}/\Phi_{\rm MAD}$, with $\Delta\ll1$ corresponding to the thin-disc regime and $\Delta\to1$ corresponding to the MAD state. The spin evolution in these two regimes is characterised by the spin-up parameters $s_{\rm NT}(a_*)$ and $s_{\rm MAD}(a_*)$, respectively, with the latter accounting for both the accretion torque and the electromagnetic extraction of energy and angular momentum through the BZ mechanism \citep{Lowell2024}. 
The mass accretion rate reaching the BH, $\dot M_{\rm in}$, is calculated from Equation~\ref{eq:xi}. The evolution of the BH mass and spin is described by
\begin{equation}
\label{eq:spin_mass_evo}
\begin{aligned}
    \frac{da_*}{dt}
    &=
    \frac{\dot{M}_{\rm in}}{M_{\rm BH}}
    \left[
    (1-\Delta)\,s_{\rm NT}(a_*)
    +\Delta\,s_{\rm MAD}(a_*)
    \right],\\
    \frac{dM_{\rm BH}}{dt}
    &=
    \dot{M}_{\rm in}
    \left[
    (1-\Delta)\,e_{\rm in}
    +\Delta\left(e_{\rm hd}-\eta_{\rm em}(a_*)\right)
    \right],
\end{aligned}
\end{equation}
where $e_{\rm in}$ is the spin-dependent specific energy at the innermost stable circular orbit (ISCO) in the NT regime, while $e_{\rm hd}$ is the constant hydrodynamic energy flux onto the BH in the MAD regime. The functions $s_{\rm NT}$ and $s_{\rm MAD}$ and the constant $e_{\rm hd}$ are taken from \citet{Wu2025}, while the electromagnetic jet efficiency, $\eta_{\rm em}$, follows \citet{Lowell2024}. Spin equilibrium ($da_*/dt\to0$) can arise from torque balance or declining accretion, with $a_{*,\rm eq}$ denoting the latter case.

The magnetic flux at which the accretion flow reaches the MAD state, $\Phi_{\rm MAD}$, is obtained by equating the BZ jet power at saturation to the MAD jet power, $L_{\rm j,BZ}(\Phi_{\rm MAD})=\eta_{\rm em}(a_*)\dot{M}_{\rm in}c^2$. This gives
\begin{equation}
\label{eq:phi_MAD}
    \Phi_{\rm MAD} =
    \sqrt{\frac{16\pi}{\kappa\,f(a_*)\,c}}
    \left(
    \frac{
    \sqrt{\eta_{\rm em}(a_*)\,\dot{M}_{\rm in}c^2}
    }{\omega_{\rm H}}
    \right)r_{\rm g}.
\end{equation}
As $\Phi_{\rm BH}$ approaches $\Phi_{\rm MAD}$, the magnetic pressure becomes dynamically important and increasingly impedes the accretion flow \citep{Igumenshchev+03,Narayan2003}.

Once the MAD state is reached, the magnetic flux saturates at $\Phi_{\rm MAD}$ and the jet power is set by the mass accretion rate. For $a_*=0.7$, corresponding to $\eta_{\rm em}\simeq0.45$, the MAD jet power is
\begin{eqnarray}
\label{eq:L_Mad}
    L_{\rm j, MAD} 
    &=&
    \eta_{\rm em}(a_*)\,\dot{M}_{\rm in}c^{2},
    \\
    &=&
    8.02\times10^{52}
    \left(\frac{\eta_{\rm em}}{0.45}\right)
    \left(\frac{\dot M_{\rm in}}
    {0.1\,M_\odot\,{\rm s^{-1}}}\right)
    {\rm erg\,s^{-1}}\ .
    \nonumber
\end{eqnarray}

To determine when the MAD state is reached, the evolution of the magnetic flux threading the BH event horizon must be specified. The accumulation of magnetic flux is parametrised following the prescriptions of \citet{Tchekhovskoy2015} and \citet{Wu2025} as
\begin{equation}
\label{eq:phi_b}
    \Phi_{\rm BH} =
    \Phi_{\rm BH,0}
    \left(\frac{M_{\rm BH}}{M_{\rm BH,0}}\right)^{\gamma},
\end{equation}
where $M_{\rm BH,0}$ is obtained from the stellar models described in Section~\ref{s:MESA}, while $\Phi_{\rm BH,0}$ and $\gamma$ are free parameters.

\section{Results}
\label{s:results}
Progenitors with $M_{\rm ZAMS}=20$--$40\,M_\odot$ and initial rotation $\hat{\Omega}_0=0.8$ are considered. Each model is initialised at disc formation with a BH mass $M_{\rm BH,0}$, spin $a_{*,0}$, and magnetic flux $\Phi_{\rm BH,0}$. The coupled evolution of these quantities and the resulting jet power is then followed from the pre-MAD phase through magnetic saturation and into the MAD regime. The free parameters $\Phi_{\rm BH,0}$, $\xi$, and $\gamma$ are explored using Markov Chain Monte Carlo (MCMC) sampling to identify the regions of parameter space consistent with the observed $E_{\gamma,\rm iso}$--$T_{90,z}$ distribution. 
Uniform priors are adopted for $\log_{10}(\Phi_{\rm BH,0}/{\rm G\,cm^2})\in[26,30]$, $\xi\in[0.03,0.95]$, and $\gamma\in[0,10]$. The likelihood is based on the joint probability density of the observed log-energy and log duration. Models are restricted to $T_{90,z}<250\,\mathrm{s}$ and $10^{50}\,\mathrm{erg}<E_{\gamma,\mathrm{iso}}<1.4\times10^{53}\,\mathrm{erg}$.

\begin{figure}
    \centering
    \includegraphics[width=0.95\columnwidth]{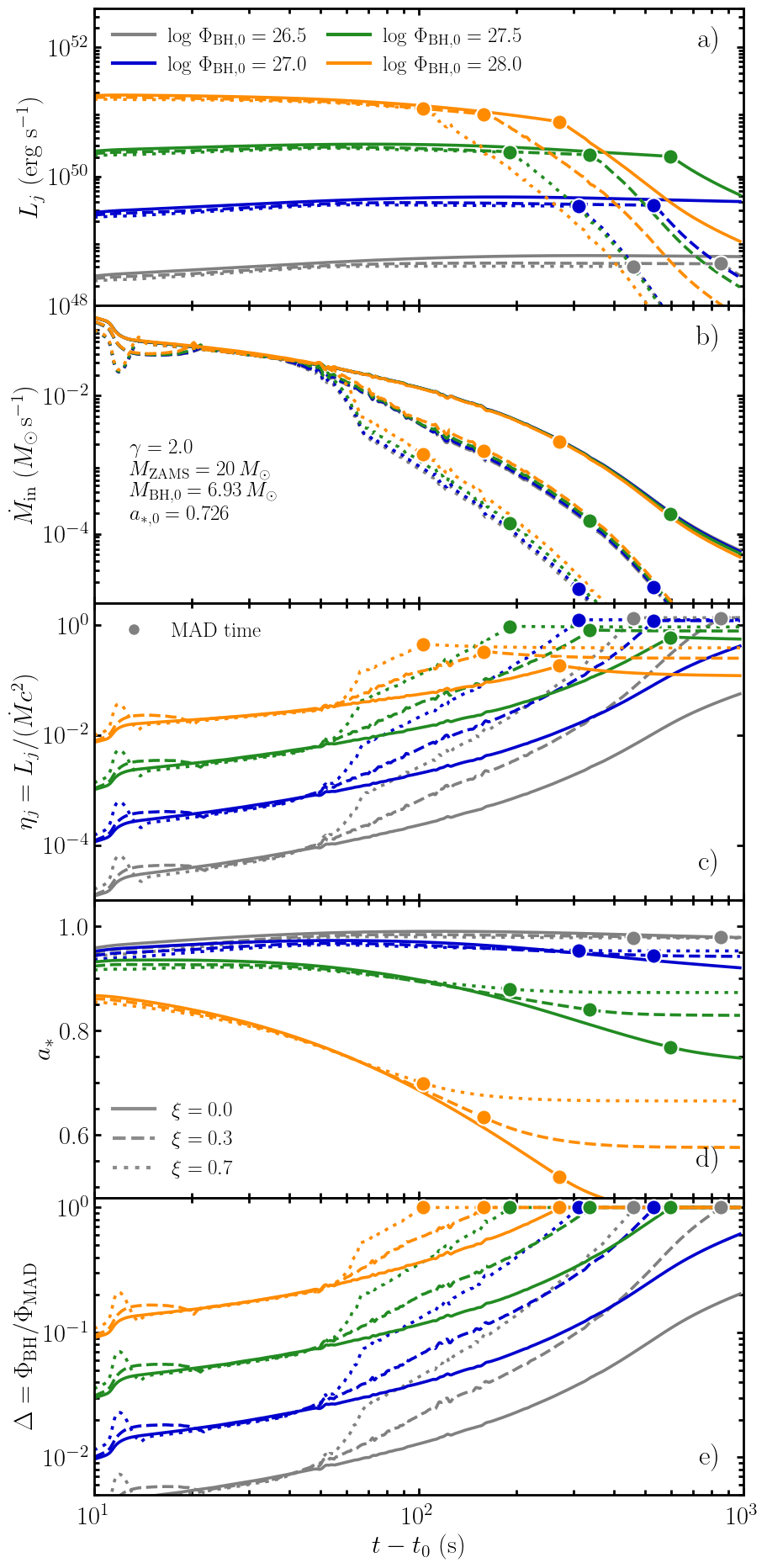}
\caption{Evolution of jet power and BH properties. Panels (a)--(e), from top to bottom, show the temporal evolution of the jet luminosity ($L_{\rm j}$), mass accretion rate ($\dot{M}_{\rm in}$), jet efficiency ($\eta_{\rm j}$), BH dimensionless spin ($a_*$) and magnetic-flux ratio ($\Delta$) for a $M_{\rm ZAMS}=20\,M_\odot$ progenitor. Different colours denote the initial magnetic fluxes ($\Phi_{\rm BH,0}=10^{26.5},\,10^{27.0},\,10^{27.5},\,10^{28.0}\,{\rm G\,cm^{2}}$), while line styles indicate the mass-loss indices ($\xi=0.0,\,0.3,\,0.7$, see Equation~\ref{eq:xi}). The adopted $\gamma$ value (see Equation~\ref{eq:phi_b}), as well as the initial BH mass and spin, are also listed. Circles indicate the onset of the MAD state.}
    \label{f:40M_MAD}
\end{figure}

In order to illustrate the evolution of the system from the pre-MAD to the MAD state, a subset of models spanning different initial magnetic fluxes and disc outflow indices is presented. Figure~\ref{f:40M_MAD} shows the temporal evolution of the jet power ($L_{\rm j}$, panel a), the mass accretion rate ($\dot{M}_{\rm in}$, panel b), the jet efficiency ($\eta_{\rm j}=L_{\rm j}/\dot{M}_{\rm in}c^2$, panel c), the dimensionless BH spin ($a_*$, panel d), and the magnetic-flux ratio ($\Delta=\Phi_{\rm BH}/\Phi_{\rm MAD}$, panel e) for a $20\,M_\odot$ progenitor, with $M_{\rm BH,0}=6.93\,M_\odot$, $a_{*,0}=0.72$, and $\gamma=2$. Line styles denote different disc outflow indices, while colours indicate different initial magnetic fluxes.

Prior to magnetic saturation, $L_{\rm j}$ remains approximately constant, with higher initial magnetic fluxes corresponding to systematically larger luminosities (panel a). This behaviour can be understood by combining $L_{\rm j,BZ}\propto \Phi_{\rm BH}^{2}\Omega_{\rm H}^{2}$ with Equation~\ref{eq:phi_b}, and using $\Omega_{\rm H}\propto \omega_{\rm H}/M_{\rm BH}$, which gives $L_{\rm j,BZ}\propto f(a_*)\omega_{\rm H}^{2}M_{\rm BH}^{2\gamma-2}$. For the $\gamma=2$ case shown here, the growth of $M_{\rm BH}$ tends to increase the jet power, while the simultaneous spin-down reduces $\omega_{\rm H}$, with the two effects approximately compensating each other. Once the MAD state is reached, $L_{\rm j}$ follows the decline in $\dot{M}_{\rm in}$ (Equation~\ref{eq:L_Mad}), since the BH spin remains nearly constant. Panel (b) shows that $\dot{M}_{\rm in}$ decreases with time, with larger $\xi$ yielding lower accretion rates due to stronger disc outflows. The jet efficiency increases towards magnetic saturation (panel c) and becomes approximately flat after MAD onset because $L_{\rm j}$ and $\dot{M}_{\rm in}$ decline similarly. For some models, $\eta_{\rm j}>1$ because the BZ mechanism extracts rotational energy from the BH, allowing the jet power to exceed the rest-mass energy flux supplied by accretion. 
In panel (d), the BH spin evolution depends strongly on the magnetization, with weakly magnetised models initially spinning up due to a larger torque provided by the accreting matter, whereas the most strongly magnetised cases spin down due to stronger magnetic torques. Finally, the magnetic-flux ratio $\Delta$ (panel e) increases continuously until the MAD state is reached, which occurs earlier for larger $\Phi_{\rm BH,0}$ and larger $\xi$.

Next, the suite of models listed in Table~\ref{tab:model-grid} and a range of initial magnetic fluxes at the BH horizon are used to assess the agreement of the jet models with a sample of lGRBs from the \textit{Swift} GRB catalogue \citep{Gehrels2004}\footnote{\url{https://swift.gsfc.nasa.gov/archive/grb_table/}}. The sample includes GRBs with observer-frame durations $T_{90}>2$~s, measured redshifts, and valid BAT fluence measurements in the 15--150~keV energy band. The energetics and duration of the prompt emission are characterised by the isotropic-equivalent gamma-ray energy $E_{\gamma,\rm iso}$ and the prompt duration $T_{90}$, while the isotropic-equivalent kinetic energy $E_{\rm k,iso}$ is inferred from afterglow modelling. Observationally, these imply a prompt radiative efficiency
$\eta_\gamma \equiv E_{\gamma,\rm iso}/(E_{\gamma,\rm iso}+E_{\rm k,iso})$ that remains highly uncertain and model dependent \citep[e.g.][]{Fan2006,Zhang+09,Beniamini+16}. Here we assume the prompt $\gamma$-ray efficiency to be $\eta_\gamma=20$\,per\,cent.

In what follows, the onset of the MAD regime, $t_{\rm MAD}$, is taken as the time when the relativistic jet is launched by the central engine. At this stage, the magnetic flux threading the BH has reached saturation and a strong, large-scale magnetic configuration is established near the horizon \citep{Tchekhovskoy2011}. GRMHD simulations of collapsars indicate that relativistic jets are associated with BHs that are close to, or have reached, magnetic saturation \citep{Gottlieb2023}, while sustained BZ jet activity requires a continued supply of large-scale magnetic flux \citep{Gottlieb2022MNRAS}. The GRB energetics and duration are calculated from $t_{\rm MAD}$ onward.

\begin{figure*}
    \centering
    \includegraphics[width=0.85\textwidth]{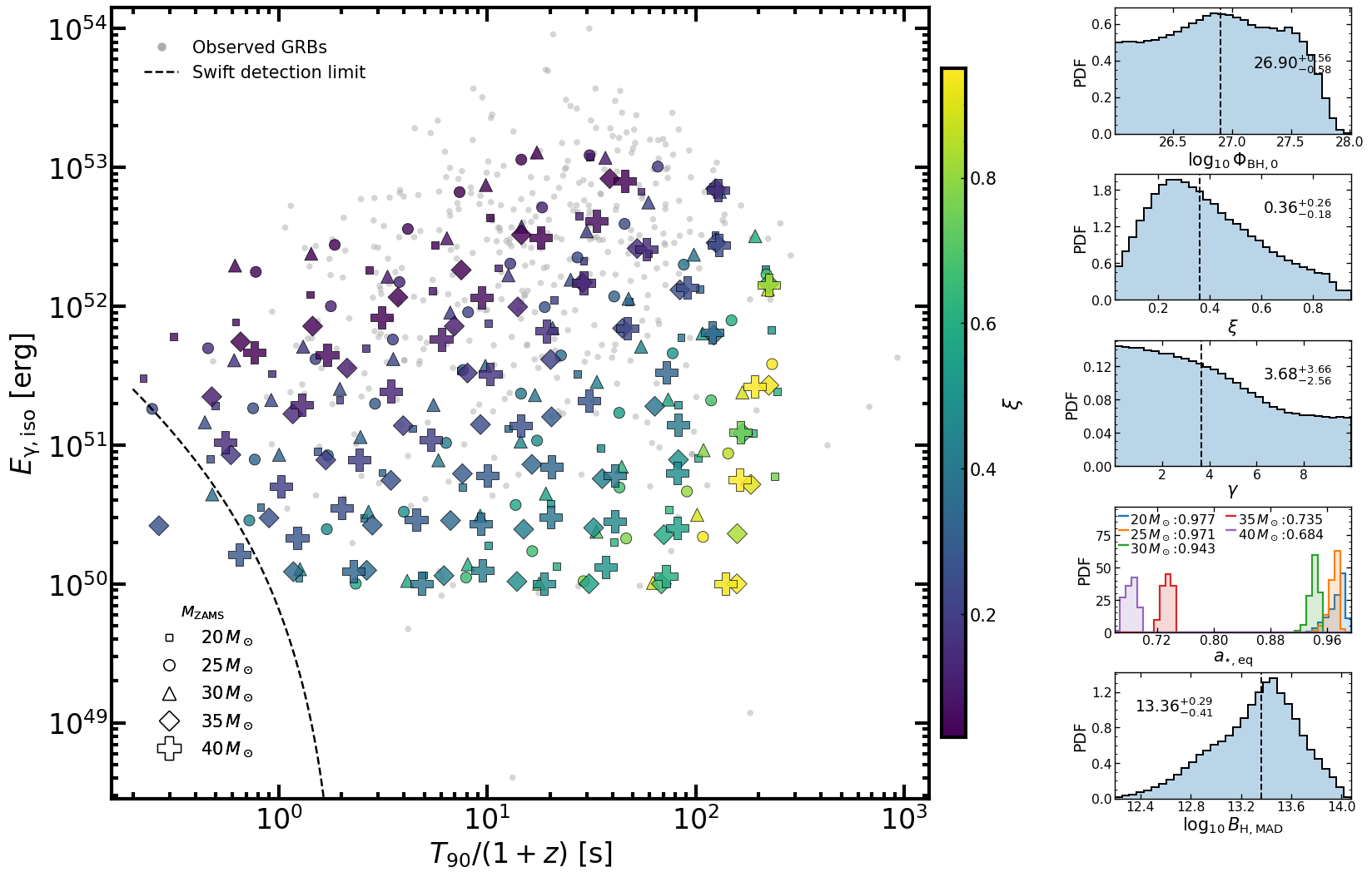}
    \caption{ Synthetic $E_{\gamma,\rm iso}$--$T_{90,z}$ distribution of lGRBs. Grey points represent 397 \textit{Swift} observations, while coloured symbols show the model predictions for progenitors with $M_{\rm ZAMS}=20$, $25$, $30$, $35$, and $40\,M_\odot$. The dashed line in the energy--duration plane indicates the estimated \textit{Swift}/BAT detection limit. Different symbols denote the progenitor mass, while the colour scale indicates the disc outflow parameter, $\xi$. For all models, the observable evolution is measured from the onset of the MAD state, and a fixed jet breakout time of $5\,{\rm s}$ after MAD onset is adopted. The right-hand panels show the marginalised distributions of $\Phi_{\rm BH,0}$, the disc outflow index $\xi$, the magnetic-flux evolution index $\gamma$, the accretion-decay equilibrium spin $a_{*,\rm eq}$, and the magnetic field threading the BH at MAD onset, $B_{\rm H,MAD}$. The dashed vertical lines mark the medians, and the quoted uncertainties correspond to the 16th and 84th percentiles.}
    \label{f:Eiso_40M}
\end{figure*}
The total energy injected by the central engine can be divided into two phases: (i) the pre-breakout phase ($t_{\rm MAD}<t<t_{\rm bo}$), during which the jet propagates inside the star (and only a fraction of the power is retained in the escaping jet with the remaining power inflating a pressurised cocoon), and (ii) the post-breakout phase ($t>t_{\rm bo}$), when the jet breaks out of the star and propagates freely. 
The total injected energy that can be later radiated is $E_{\rm tot} = E_{\rm pre} + E_{\rm post}$, where $E_{\rm pre} \equiv \frac{1}{2} \int_{t_{\rm MAD}}^{t_{\rm bo}} L_{\rm j}(t) dt$ (assuming that half of the injected energy feeds the cocoon; see \citealt{Nakar-Piran-17}) and $E_{\rm post} \equiv \int_{t_{\rm bo}}^{t_{\rm off}} L_{\rm j}(t)dt$, with $t_{\rm off}$ defined as the time at which the supply of fallback material from the stellar envelope is exhausted, and the prompt $\gamma$-ray energy is $E_{\gamma} = \eta_{\gamma} E_{\rm tot}$.
The isotropic-equivalent energy, $E_{\gamma,\rm iso}=E_\gamma/(1-\cos\theta_{\rm j})$, depends on the narrow half-opening angle of the jet post-breakout, where $\theta_{\rm j}\sim0.05$--$0.4$ rad has been inferred from observations of jet breaks in the afterglow phase \citep[e.g.,][]{Frail+01}. A jet half-opening angle of $\theta_{\rm j}=5^\circ$ is adopted.
The jet is launched as a Poynting-flux-dominated outflow near the launching radius; however, its magnetisation can drop while it is still propagating inside the star due to MHD instabilities, e.g., the kink instability \citep{Bromberg-Tchekhovskoy-16,Gottlieb2022ApJ}, which may alter its propagation velocity and angular structure. A fixed jet breakout time of 5~s from the onset of the MAD state is adopted, consistent with breakout times of up to $\sim10$~s depending on the progenitor and jet properties \citep{Tchekhovskoy2015,Morales-Rivera+26}. The prompt duration in the source frame is then estimated as $T_{90,z}\equiv T_{90}/(1+z)\approx t_{\rm off}-t_{\rm bo}$, where $z$ is the source redshift. 

Figure~\ref{f:Eiso_40M} compares the synthetic GRB population with Swift bursts in the $E_{\gamma,\rm iso}$--$T_{90,z}$ plane for all the progenitor masses ($M_{\rm ZAMS}=20$--$40\,M_\odot$). Only those models that reproduce the properties of the Swift sample have been selected. Grey points represent the observed GRBs, while the coloured symbols show the model predictions sampled from the grid of models. Different symbols denote the progenitor mass and the colour scale indicates the disc outflow parameter $\xi$. The right-hand panels show the distributions of $\Phi_{\rm BH,0}$, $\xi$, $\gamma$, $a_{*,\rm eq}$, and the magnetic field threading the BH at MAD onset, $B_{\rm H,MAD}$, for the selected models. 
The distribution of the accretion-decay equilibrium spin ($a_{*,\rm eq}$), for which $da_*/dt\to0$ as the accretion rate declines, varies with progenitor mass and has characteristic values of $a_{*,\rm eq}\simeq0.94$--$0.98$ for the 20--30~$M_\odot$ models, decreasing to $\simeq0.73$ and $\simeq0.68$ for the 35 and 40~$M_\odot$ progenitors, respectively. These equilibrium spins are already approximately attained at MAD onset, with negligible subsequent spin evolution. To test the effect of fixing $\eta_\gamma$ and $\theta_{\rm j}$, we allowed up to $1\,\mathrm{dex}$ of scatter in the energy conversion factor that combines the two parameters. This scatter produced negligible changes in the MCMC posteriors.

\section{Discussion}
\label{s:summary}
The assumption that relativistic jets are launched at MAD onset is motivated by recent GRMHD simulations that show that Poynting-flux-dominated outflows that are able to break out of the star are efficiently launched only near the time when accretion switches to the MAD state \citep[e.g.,][]{Gottlieb2022MNRAS,Gottlieb2022ApJ}. All the models reach the MAD regime when the accretion rate is declining steeply, which also causes the jet power to decline steeply due to its linear dependence on the accretion rate. This behaviour is in contrast with the expectation that the jet power should remain approximately constant \citep{Tchekhovskoy2015} so that it can power the prompt emission that, on average, shows a constant $\gamma$-ray luminosity \citep{McBreen+02}. There is no strong empirical evidence for a constant jet power. In the present models, the jet power remains approximately constant during the pre-MAD phase. However, for the adopted radiative efficiency and jet opening angle, models in which the jet is launched before MAD onset tend to overproduce the observed GRB energetics.

The timescale for MAD onset depends sensitively on the initial magnetic flux at the BH horizon and the strength of disc outflows as determined by $\xi$. Larger values of $\Phi_{\rm BH,0}$ increase the pre-MAD jet power, whereas larger values of $\xi$ reduce $\dot{M}_{\rm in}$ and hence the post-MAD jet power. Both effects lead to an earlier onset of the MAD state. The models with larger $\Phi_{\rm BH,0}$ preferentially populate the high-$E_{\gamma,\rm iso}$ region of the observed distribution, whereas lower-energy events are preferentially associated with $\log_{10}(\Phi_{\rm BH,0}/{\rm G\,cm^{2}})\lesssim27$.

When comparing with the observed sample of GRBs, an initial magnetic flux distribution with a median value of $\log_{10}(\Phi_{\rm BH,0}/{\rm G\,cm^{2}})\simeq26.90$ is obtained \citep[consistently with ][]{Tchekhovskoy2015,Wu2025}. The distribution drops off rapidly towards larger values. The corresponding magnetic field threading the BH at the onset of the MAD state has a median value of $\log_{10}(B_{\rm H,MAD}/{G})=13.36^{+0.29}_{-0.41}$.
Assuming magnetic-flux conservation during stellar collapse, the progenitor surface magnetic field is estimated to be $B_*=\Phi_{\rm BH,0}/(4\pi R_*^2)\sim10^4$~G \citep[see also][]{Tchekhovskoy2015}.

A modest disc-outflow parameter, $\xi=0.36^{+0.26}_{-0.18}$, is favoured by the observed $E_{\gamma,\rm iso}$--$T_{90,z}$ distribution, showing that the fraction of fallback material removed through disc outflows can be constrained by the GRB population. There is considerable uncertainty in estimating the true value of $\xi$. Previous estimates include $\xi\sim0.8$ from 3D MHD simulations \citep{Pen+03} and $\xi\sim0.3$ from accretion flow models of Sgr A$^*$ \citep{Yuan+03}. We provide the first estimate of $\xi$ directly from the observed sample of GRBs. In contrast, $\gamma$ is less well constrained but favours values near unity.

BHs have high spins at the onset of disc formation ($a_{*,0}\sim0.62$--$0.84$) and do not need to reach the low values of $a_*\sim0.2$ by the onset of the MAD phase that have been invoked when (non-wobbling) jets are launched by MADs \citep{Gottlieb2023}. Within the semi-analytical framework, the observed lGRB population can instead be reproduced with high BH spins. The equilibrium spins are substantially larger than the torque-equilibrium spin $a_{*,\rm eq}^{\rm torque}\sim0.07$ found in fully MAD GRMHD calculations \citep{Lowell2024,Jacquemin-Ide2024}, mainly because only a small amount of mass is accreted after MAD onset. As the accretion rate declines, $da_*/dt$ can approach zero before torque equilibrium is reached (see Equation~\ref{eq:spin_mass_evo}). The observed $E_{\gamma,\rm iso}$--$T_{90,z}$ distribution can thus be reproduced with high BH spins, indicating that reaching the low-spin torque equilibrium is not required to explain the observed lGRB population.

In the models that reproduce the properties of the observed GRB sample, the MAD state is reached several minutes after disc formation. 
The energy extracted during the pre-MAD phase may therefore power other types of outflows. For example, the model with $\log_{10}(\Phi_{\rm BH,0}/{\rm G\,cm^2})=27$ and $\xi=0.3$ yields $L_{\rm j,BZ}\simeq3\times10^{49}\,{\rm erg\,s^{-1}}$ and $t_{\rm MAD}\simeq600\,{\rm s}$, resulting in an accumulated outflow energy of $E\simeq2\times10^{52}\,{\rm erg}$. This energy is similar to the kinetic energy estimated for broad-lined Type Ic supernovae associated with collapsar GRBs and engine-driven supernovae \citep[e.g.,][]{Galama+98,Cano+17}.

If the delay in jet launching is comparable to the free-fall time of stellar material along the rotational axis, the jet may propagate inside an evacuated funnel, minimising the resistance from the stellar material. This has important implications for the jet angular structure, which is typically argued to result from the strong interaction of the sub-relativistic jet with the stellar medium that confines it. Reduced interaction with the stellar material may also allow the jet to remain strongly magnetised up to the coasting radius.

Furthermore, the stellar material unbound in the supernova explosion, travelling at $\beta_{\rm SN}\sim0.1$--$0.3$, may collide with the jet at a distance $d_{\rm coll}=[\beta_{\rm SN}/(1-\beta_{\rm SN})]ct_{\rm MAD}=(2$--$8)\times10^{12}(t_{\rm MAD}/600\,{\rm s})\,{\rm cm}$ (comparable to the inferred radius of prompt emission in some GRBs). The kinetic energy of the material that interacts with the jet is $E_{\rm k}=(\Delta\Omega/4\pi)E_{\rm SN}=(\theta_j^2/4)E_{\rm SN}\simeq5\times10^{49}(\theta_j/0.1)^2$\,erg, where $\theta_j$ is the typical jet-opening/core angle. Such an interaction could contribute to the prompt GRB emission, although this possibility is not explored in the present work.

An interesting implication of BZ-powered jets is the existence of large-scale ordered magnetic fields in the ejecta that persist after the jet breaks out of the star \citep{Bromberg-Tchekhovskoy-16}. This magnetic energy is then dissipated through magnetic reconnection \citep{Lyutikov-Blandford-03} or MHD instabilities \citep[e.g.,][]{Gill+18} to produce the prompt emission. If the $\gamma$-ray photons are produced via optically thin synchrotron emission, then such magnetic fields would lead to high levels ($\gtrsim50$ per cent) of linear polarisation \citep{Gill+20}. Similar or even higher levels of polarisation have been measured in some GRBs, albeit with large uncertainties, whereas other GRBs exhibit much lower polarisation ($\lesssim10$ per cent; see, e.g., Figure~14 of \citealt{Gill2021}). Consistently low levels of polarisation ($\lesssim10$ per cent) in synchrotron emission would instead favour weakly magnetised jets that would require significant magnetic dissipation before jet breakout.

\section{Conclusions}\label{sec:conclusions}
In this work, it is shown that BZ-powered jets launched by a MAD can reproduce the observed $E_{\gamma,\rm iso}$--$T_{90,z}$ distribution of lGRBs detected by \textit{Swift}/BAT. Using time-dependent accretion histories extracted from \textsc{MESA} progenitors, combined with the semi-analytical framework of \citet{Lowell2024} and \citet{Wu2025}, the coupled evolution of the accretion disc, BH mass and spin, and magnetic flux at the event horizon is followed during the collapsar phase. The accretion flow ultimately transitions to a MAD state across a broad range of progenitor masses, with the timing of MAD onset primarily set by the horizon magnetic flux at disc formation and the time-dependent accretion rate limited by disc outflows.

Modest disc outflows ($\xi\sim0.36$) and horizon magnetic fields of a few $\times10^{13}\,{\rm G}$ at MAD onset are favoured by the observations. The MAD-driven jets are launched by rapidly rotating BHs with dimensionless spins $0.7 \lesssim  a_* \lesssim 1$. The low-spin torque equilibrium predicted for sustained MADs is not reached owing to the declining accretion rate. The MAD onset and jet launch are delayed by several minutes after disc formation, and the energy extracted via the BZ mechanism during the pre-MAD phase ($E\sim10^{52}$~erg) may account for the kinetic energy of GRB-associated supernovae.
\section*{Acknowledgements}
LGG gratefully acknowledges the support of the Simons Foundation (MP-SCMPS-00001470, N.G.) DLC acknowledges support from the DGAPA/PAPIIT grant IA104726.

\section*{Data Availability}
The data underlying this article will be shared upon reasonable request to the corresponding author. The observational GRB data are publicly available through the \textit{Swift} GRB catalogue.

\bibliographystyle{mnras}
\bibliography{refs} 

\appendix
\bsp
\label{lastpage}
\end{document}